\documentclass[aps,prl,reprint,secnumarabic,amsmath,amssymb,floatfix,nofootinbib,nobibnotes]{revtex4-2}
\usepackage[T1]{fontenc}
\usepackage[utf8]{inputenc}
\usepackage{lmodern}
\usepackage{microtype}
\usepackage{graphicx}
\usepackage{array}[=2016-10-06] % Compatible with REVTeX tables on TeX Live 2026
\usepackage{booktabs}
\usepackage{xcolor}
\usepackage{tikz}
\definecolor{linkblue}{HTML}{144F74}
\usepackage[unicode,colorlinks,linkcolor=linkblue,citecolor=linkblue,
            urlcolor=linkblue,bookmarksnumbered]{hyperref}
\hypersetup{pdftitle={A witness of nonclassical information integration in artificial and living systems}}
\graphicspath{{figures/}}
\newcommand{\ket}[1]{\lvert #1\rangle}
\newcolumntype{L}[1]{>{\raggedright\arraybackslash}p{#1}}
\renewcommand{\thetable}{\arabic{table}}
\begin{document}

\title{A witness of nonclassical information integration in artificial and living systems %A formulation of quantum integration theory \texorpdfstring{\\}{ }% as a nonclassicality witness for silicon and carbon computation
}
% Add authors and affiliations here.
 \author{Daniele Faccio}
 \affiliation{School of Physics \& Astronomy, Advanced Research Centre, University of Glasgow, 11 Chapel Lane, G11 6EW  Glasgow, UK}

\begin{abstract}

A defining feature of many complex systems, from biological brains to artificial neural networks, is their ability to combine information distributed across their constituent parts into a coherent whole. Integrated information seeks to quantify this collective property. A fundamental question then is whether quantum mechanics allows physical systems to integrate information in ways that are inaccessible to classical systems with equivalent local resources. Establishing the presence of quantum processes within individual components is insufficient to answer this question, whilst characterising the complete dynamics of complex networks is generally impractical. Here we introduce an experimentally accessible measure of integrated information, inspired by integrated information theory that was originally introduced in neuroscience as a measure of consciousness, and derive a classical upper bound that is independent of network size and connectivity. For networks with one bit per site, this bound is two bits.
We implement a physical experiment on quantum hardware (IBM) and demonstrate a violation of this bound  using four superconducting qubits. Two network configurations preserved quantum information along every connection, yet only one exceeded the classical limit on integrated information. 
We further apply the framework to recordings from pairs of mutually inhibitory crab neurons, showing that integrated information can distinguish between different mechanisms underlying similar patterns of neural activity.
Our results establish a route towards experimentally determining whether biological and artificial systems exploit quantum mechanics to achieve forms of information integration that are fundamentally inaccessible to their classical counterparts.
\end{abstract}
\maketitle

{\section*{Introduction.}}
Living systems perform extraordinarily complex information processing across scales, from molecular reactions to neuronal networks and circuits in the
brain. Quantum mechanics necessarily underpins biology at the molecular scale, but a fundamental question remains unresolved:
What are the physical limits of biological information processing, and does life exploit quantum resources to behave beyond classical limits? 
%What would it mean to discover that a neuron uses quantum mechanics to process information? 
The operation of an ion channel, like that of a transistor, already depends on quantum mechanics and yet, a classical description can often predict the response of an entire circuit. The question then is at what scale and for which functions this description ceases to suffice~\cite{Cao2020,Markovic2020,fleming26}.\\
One approach, which we denote as bottom-up, starts with a molecular mechanism. Suppose that spectroscopy reveals a coherent excitation. We would then need to show how long the coherence survives, where it travels and
whether removing it alters a biological function. Even a quantum sensor that measures an excitation with ideal precision tells us little, by itself, about how or even if, a cell relies on it and for what functions~\cite{Cao2020,Li2012,DiPietra2024}.\\
A different approach, which we denote as top-down, starts with the function and aims to determine if classical models are sufficient to reproduce that function. For example, we can choose a network, intervene on its inputs and ask how
much information the network retains as a whole that its parts fail to retain separately. If every classical model with the same local resources obeys a bound, a violation would give us a reason to look for an underlying quantum physical mechanism. The same question can be applied to circuits built in silicon and to neurons in living tissue.\\
Experimentally, one could start with a table of transition probabilities in one basis, such that a classical device can sample the corresponding row for any input we choose. To go further,
we specify the number of states available at each site~\cite{Hendrych2012} and probe the
same physical update in complementary bases. For example, a device can transmit the labels
0 and 1 perfectly while erasing the relative phase of a superposition, something that a complementary basis measurement could reveal.
Said differently, the top-down approach can be reformulated into asking if  complementary measurements can reveal information shared across a network that no
classical model with the same local resources could account for.\\
Most of the defining capabilities of living and artificial systems emerge from the collective processing of information across networks of interacting components, in the sense a single isolated neuron does not recognise a face and a single transistor does not generate language. These capabilities arise through the coordinated processing of information distributed across many components. Understanding the role of quantum mechanics in such systems therefore requires us to establish whether quantum phenomena influence the collective organisation of information processing. The observation of quantum coherence or entanglement within individual components, whilst of considerable physical interest, does not by itself establish such a connection.\\
Integrated information provides a particularly natural framework in which to address this question. Originally introduced in the context of theories of consciousness \cite{Tononi2016}, its underlying premise is that a system considered as a whole may retain information beyond that retained independently by its constituent parts. This perspective is particularly intriguing in the context of quantum mechanics, where the relationship between the information contained in a composite system and that contained in its individual components is fundamentally different from that permitted by classical physics. It is therefore natural to ask whether this distinction translates into different physical limits on the ability of classical and quantum systems to integrate information.\\
Here, we derive an integrated information bound for networks of any size and test it on four superconducting qubits and experimentally show that depending on how the four qubits are connected, they may not violate the classical bound indicating that the same integrated information capacity could be attained with a classical system, despite the fact that each of the nodes is ``quantum'' in the sense of maintaining the quantum coherence of the input state. Conversely, when operated e.g. in a ring configuration, the 4 qubits do indeed exhibit a level of integrated information that cannot be attained classically. We then apply our approach to recordings from living neurons. Here,  we cannot choose the inputs or the measurement basis and are thus limited to a purely classical behaviour but nevertheless, we use this example to outline a proposal for future quantum biology experiments and in the process also highlight how the integrated information analysis is able to separate two different regimes within the neuronal network.  \\
{\bf{From integrated information to a physical test.}}
Tononi and colleagues developed integrated information theory (IIT) to relate consciousness to
the causal organisation of a physical system (see SM for an overview). IIT 2.0 asks how much less we can infer about a
system's past when we observe its parts separately as opposed to observing it as a whole~\cite{Balduzzi2008}. IIT 3.0 and 4.0 ask how
a partition changes what a system in a particular state can cause and what could have caused it~\cite{Oizumi2014,Albantakis2023IIT}.\\
Some attempts have also been made to extend this reasoning to quantum systems. Zanardi \textit{et al.} defined a measure of
integrated information for networks of qubits by comparing their cause--effect structures
before and after partitioning~\cite{Zanardi2018}. One difficulty is that the classical formulations of IIT 3.0 and 4.0 assume conditional
independence of the outputs given the full input state~\cite{Mayner2018PyPhi,Albantakis2023IIT}. For two units $A$ and $B$, with primes denoting the next time step, this can be expressed as
\begin{equation}
 \label{eq:conditional-independence}
 P(A',B'\mid A,B)=P(A'\mid A,B)P(B'\mid A,B).
\end{equation}
In other words, once we know the initial state of the entire network, knowing the output of one site does not provide information about the output of the other (as may instead occur in the presence of  a shared source of noise or in the presence of quantum correlations). The joint probability of the two outputs can therefore be written as the product of their individual probabilities (and each output may still depend on both inputs).\\
In their quantum formulation at the level of individual mechanisms, Albantakis \textit{et al.}
modified this assumption to retain correlations due to entanglement~\cite{Albantakis2023Quantum}.\\
However, conditional independence in IIT serves an important conceptual purpose by preventing correlations arising from unobserved common causes from being attributed to the intrinsic causal organisation of a system. Indeed, biological systems are particularly susceptible to shared environmental fluctuations, common synaptic inputs and unobserved degrees of freedom that could appear as a highly integrated system even when none of the neurons have any causal influence on each other.\\
Here we deliberately relax this requirement of conditional independence. We do this precisely because the objective is to establish an upper bound to classical behaviour of {\emph{any}} kind, including spurious correlated (classical) noise effects. The objective is to establish an upper bound on the information that can be retained collectively by any classical network of specified local dimension, including explicitly networks subject to arbitrarily correlated stochastic fluctuations. A violation of this stronger bound therefore would not be explainable by any classical dependence and closes the loophole of shared classical noise.\\
The essence of what follows therefore relies on the IIT 2.0 formulation, ``How much more information does a system as a whole provide about its past, compared to the information provided by its individual parts?''. We refer to this additional information as \emph{integrated information across a partition}.
We retain the full joint output distribution and, for each bipartition, average this additional
information over the outputs produced by independent, uniformly distributed inputs. The smallest of these
averages, without normalisation, defines our \emph{integrated information witness} $W$. Taking the minimum means that a violation has to survive every way of dividing the network in two. Supplementary Information~\ref{supp:tutorial} compares $W$ with the different versions of $\Phi$ for the same two-bit example.
\\
{\bf{What two outputs tell us about the past.}}\\
We start with a simple but representative example.
We prepare two independent fair bits, propagate them through the network and one-step later read the outputs, for example, we could find $A'B'=01$.
If each site retains its own bit (self-copy), the input was $01$. If the sites exchange their bits
(SWAP), the input was $10$. In either case, knowing the rule and both outputs tells us
exactly which of the four equally likely inputs we prepared.\\
Now we give two observers just one output each and ask for the previous value at that same site. Under self-copy both observers answer correctly. Under SWAP, $A'=0$ tells the
first observer that $B=0$ but leaves $A$ equally likely to be zero or one. The second
observer is equally uncertain about $B$. Each observer is therefore missing one bit. As soon as they compare notes,
they can recover both bits.\\
%
%This is in essence the central point of IIT 2.0  partition~\cite{Balduzzi2008} and that we build on here.
We can formalise this simple example using the expression for integrated
information given by Barrett and Seth~\cite[Eq.~0.26]{Barrett2011}. Consider a system
divided into two parts $A$ and $B$, with $A'$ and $B'$ denoting their respective
states one time step later. The integrated information across this partition is
\begin{equation}
 \label{eq:cut-loss}
 W_{A\mid B}=I(AB:A'B')-I(A:A')-I(B:B').
\end{equation}
Here the mutual information $I(X:Y)$ measures how much knowing $Y$ reduces our
uncertainty about $X$. The first term measures how much information the system
as a whole retains about its past. The remaining two terms measure how much
each part retains about its own past. The difference between these tells us how much more the two observers learn when they compare notes.\\
For the classical witness we prepare the inputs independently, with all states
of each site equally likely. Under these conditions, $W_{A\mid B}$ is necessarily
non-negative, even when the noise at different sites is correlated
(see Supplementary Information~\ref{supp:tutorial}).\\
Both self-copy and SWAP preserve the entire two-bit input. With self-copy, each
observer can account for one bit locally, giving $2-1-1=0$. With SWAP neither
observer can infer their own site's past until they compare notes. When combined together,
they recover both bits, giving $2-0-0=2$ bits of integrated information.\\
We now consider two independent fair bits and toss a fair coin $Z$ to flip both
or neither. With $\oplus$ denoting addition modulo two,
\begin{equation}
 \label{eq:shared-flip}
 A'=A\oplus Z,\qquad B'=B\oplus Z.
\end{equation}
For input $00$, only $00$ and $11$ occur, violating conditional independence
in Eq.~\eqref{eq:conditional-independence}.
Each output alone tells us nothing, yet together they reveal the parity
$A'\oplus B'=A\oplus B$. Shared noise thus gives $W=1$ bit even though neither
site causally influences the other (Supplementary Information~\ref{supp:shared-noise}).
How large, then, can $W$ become in a classical network if we allow even the noise to
be shared?\\

\section*{A classical limit for a network of any size.}
We start again with an intuitive example. We take eight sites arranged in a ring and prepare each bit independently,
with 0 and 1 equally likely. We then move every bit one place clockwise. This
cyclic shift preserves all eight bits but we can still ask how many bits our observers recover only by comparing notes about the final states.\\
We give one observer site 1, $A$, and the observer records the other sites 2 to 8, $B$. Site 1 now
holds the bit from site 8 with no information about its own input. The
second observer can account for six of the seven inputs to $B$, i.e. only
the bit from site 8 has moved out of view. This therefore gives
$W_{A\mid B}=8-0-6=2$ bits.\\
We could take a different bipartition where e.g. we separate the odd sites from the even ones. Every bit now changes hands,
so $W_{A\mid B}=8$ bits. But which value should we assign to the ring? Following the recipe described above, we take the
\emph{smallest} value of Eq.~\eqref{eq:cut-loss} over all bipartitions,
without normalising by group size.\\ %Every bipartition cut of the ring passes at least one bit each way. 
Isolating site 1 achieves this minimum, so $W=2$ bits.
%For a fixed cut, $W_{A\mid B}$ is the average effective information of IIT 2.0. We choose the cut differently (Supplementary Information~\ref{supp:tutorial}).
%
There is nothing anything special about the ring. To generalise the reasoning, let us take any classical network
with at least two sites, isolate one site $A$ and put all the others in $B$.
Suppose we already know how much information $B$ retains about its own past,
$I(B:B')$. How much more could we learn by including the remaining site?\\
We add just two variables to our description of the network, the state $A$
before the update and the state $A'$ afterwards. Each can increase the mutual
information between past and future by at most its own Shannon entropy $H$.
In Eq.~\eqref{eq:cut-loss} we also subtract $I(A:A')$, which is non-negative.
As we show step by step in Supplementary Section~\ref{supp:one-site-proof}, this then gives us
\begin{equation}
 \label{eq:single-site}
 W_{A\mid B}\leq H(A)+H(A').
\end{equation}
If each site has at most $d$ possible states, each entropy is at most
$\log_2 d$. We need only this one cut to bound $W$, since the minimum over
all cuts cannot exceed the value for any one of them. We therefore obtain
\begin{equation}
 \label{eq:classical-bound}
 \boxed{W_{\rm C}=\min_{A\mid B}W_{A\mid B}\leq 2\log_2 d}.
\end{equation}
{Equation~\eqref{eq:classical-bound} is the central result of this paper}
and it sets the classical bound on $W$ against which we can test a physical network.
With one bit per site ($d=2$), a reliable lower bound on $W$ above two bits rules out
\emph{every} classical model with that local dimension, regardless of how the
sites are connected or how their noise is correlated.\\
The same two-bit limit applies to eight sites, a hundred or a million. The two
bits refer to one site at two different times. %We have made no assumption that the network can be broken down into independent pairs. 
We now ask how this relation is modified if we replace each bit by a qubit.\\
{\bf{Replacing each bit by a qubit.}}
We can repeat the argument that led to Eq.~\eqref{eq:classical-bound} with
one important change. Adding a classical bit can increase the mutual information
by at most one bit. Adding a qubit can increase it by as much as two.\\
The extra bit arises as a result of entanglement. Consider two maximally entangled qubits
$U$ and $V$, known as a Bell pair. Each qubit separately has a von Neumann
entropy $S$ of one bit, yet the pair as a whole is in a pure state and has
zero entropy. Their quantum mutual information is therefore
\[
 I_{\rm Q}(U:V)=S(U)+S(V)-S(UV)=1+1-0=2\ \text{bits}.
\]
Measuring either qubit in the computational basis still gives a single binary outcome.\\
%The two bits quantify the correlations between the qubits.\\
%
We need to keep track of the input without measuring it and disturbing
its phase. We therefore prepare each input as one half of an independent Bell pair
and keep the other half outside the network as a reference. For a cut
$A\mid B$, the references $R_A$ and $R_B$ take the place of the input
records in Eq.~\eqref{eq:cut-loss}. Keeping the ports fixed, we obtain
\begin{equation}
 \label{eq:choi-loss}
 \begin{aligned}
 W_{A\mid B}&=I_{\rm Q}(R_A R_B:A'B')\\
 &\quad-I_{\rm Q}(R_A:A')-I_{\rm Q}(R_B:B').
 \end{aligned}
\end{equation}
%Let us again isolate one site $A$. Starting with $I_{\rm Q}(R_B:B')$, we add just two systems, the reference $R_A$ and the output $A'$. Because quantum conditional entropy can be negative, each addition can increase the mutual information by up to \emph{twice} the entropy of the system we add 
Classically, adding a binary variable can increase the entropy of an individual subsystem by at most one bit, whilst the entropy of the combined system cannot decrease. Quantum mechanically however, both effects can occur simultaneously. Adding a qubit can increase the entropy of a subsystem by one bit whilst decreasing the entropy of the combined system by one bit, as happens when we complete an entangled pair. 
So, an additional bit of mutual information arises due to the fact  that the entropy of the whole can be smaller than the entropy of either part, thus giving a maximum increase of two bits per qubit
(Supplementary Section~\ref{supp:one-site-proof}). \\
Since $I_{\rm Q}(R_A:A')$ is non-negative, we obtain
\[
 W_{A\mid B}\leq 2S(R_A)+2S(A').
\]
For local dimension $d$, each entropy is at most $\log_2 d$. Taking the
minimum over all bipartition cuts as before gives
\begin{equation}
 \label{eq:quantum-bound}
 \boxed{W_{\rm Q}=\min_{A\mid B}W_{A\mid B}\leq 4\log_2 d}.
\end{equation}
As in the classical case, we can check this relation for two simple cases, self-copy and SWAP. Suppose we leave both
qubits at their original ports, then each output shares two bits of mutual
information with its own reference and $W=4-2-2=0$. If instead we exchange the
qubits with a SWAP, all four bits survive, but $R_A$ is now paired with
$B'$ and $R_B$ with $A'$ and we obtain $W=4-0-0=4$ bits.\\
%
%The classical and quantum exchanges give identical answers for every binary input. Yet the quantum exchange reaches twice the limit for any classical network with one bit per site. The difference becomes visible when we test whether the exchange also preserves phase (Supplementary Section~\ref{supp:quantum-record}).

\section*{Quantum transmission and integration on four sites}

\begin{figure}[tbp]
  \centering
  \includegraphics[trim=2bp 2bp 2bp 2bp,width=\linewidth]{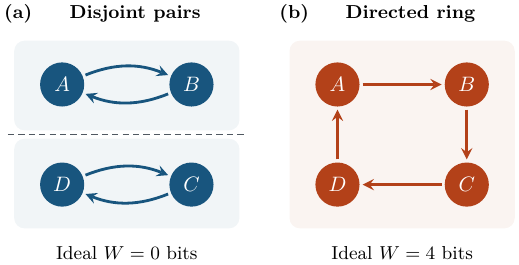}\par\vspace{\baselineskip}
  \caption{\textbf{Two ways to route four qubits.} Each arrow connects an input to its destination after one update. The labels denote fixed ports. (a) The dashed line marks the partition $AB\mid CD$. Neither exchange crosses it. (b) In the ring, the routes $B\to C$ and $D\to A$ cross the same partition in opposite directions. The arrows describe the logical operation, irrespective of the physical arrangement of the gates.}
  \label{fig:four-sites}
\end{figure}

The transmission of a qubit at every site of a quantum network does not necessarily imply that the network integrates information. As an example, we consider the two ways of connecting four sites in Fig.~\ref{fig:four-sites}. In the first, $A$ exchanges its state with $B$ and $C$ exchanges its state with $D$. In the second, each state moves one place around the ring $A\to B\to C\to D\to A$. In the absence of noise, both operations transmit all four qubits perfectly. Each of the four references retains two bits of mutual information with its destination, giving eight bits in total in either network.\\
Now give one observer the outputs at $A$ and $B$ and the other those at $C$ and $D$. For the disjoint pairs, each observer can recover both of their own inputs. Comparing notes adds nothing, so $W_{AB\mid CD}=8-4-4=0$. This single cut suffices to establish $W=0$.\\
For the ring, the first observer can recover the input at $A$ from the output at $B$, but must ask the other observer for the input at $B$. The same is true of $C$ and $D$ on the other side. Now $W_{AB\mid CD}=8-2-2=4$ bits. Could a different cut give a smaller value? Every division of a directed ring interrupts at least one route in each direction. Each interrupted route contributes two bits in the ideal quantum network. The minimum is therefore four bits, even though neither operation creates entanglement from product inputs.\\
In order to verify the experimental relevance of our approach in the real-world with real-world noise and imperfections, we performed a physical experiment on quantum hardware and implemented both configurations on the same four superconducting qubits (IBM Kingston). We kept the input and output ports fixed throughout. In each trial we prepared one of the 16 four-bit words, with all words equally represented. In one set of trials we encoded 0 and 1 as $\ket{0}$ and $\ket{1}$ (the $Z$ basis). In the other we used $\ket{\pm}=(\ket{0}\pm\ket{1})/\sqrt{2}$ (the $X$ basis). We measured all outputs in the preparation basis.\\
For each input we tested whether the label arrived at the intended output. For example, we compared the input at $B$ with the output at $A$ for the disjoint pairs and at $C$ for the ring. Testing both bases checks whether the route preserves the relative phase as well as the binary label. Supplementary Section~\ref{supp:swap-test} illustrates this distinction by varying the phase coherence of the two-qubit exchange.\\
The error rates in the two measurement bases allow us to establish a lower bound on the quantum mutual information between each input reference and its intended destination, using the entropic uncertainty relation with quantum memory~\cite{Berta2010}.\\
For any given partition, the error rates on routes that cross the partition give us a lower bound on integrated information. Conversely, information preserved within the two parts limits how much additional information can be attributed to the network as a whole.\\
We can therefore establish both upper and lower bounds on integrated information across all seven possible bipartitions using the same eight error rates per network, without reconstructing the full quantum channel. The derivation is given in Supplementary Section~\ref{supp:four-bounds}.\\
\begin{figure*}[t]
  \centering
  \includegraphics[trim=2bp 2bp 2bp 2bp,width=\linewidth]{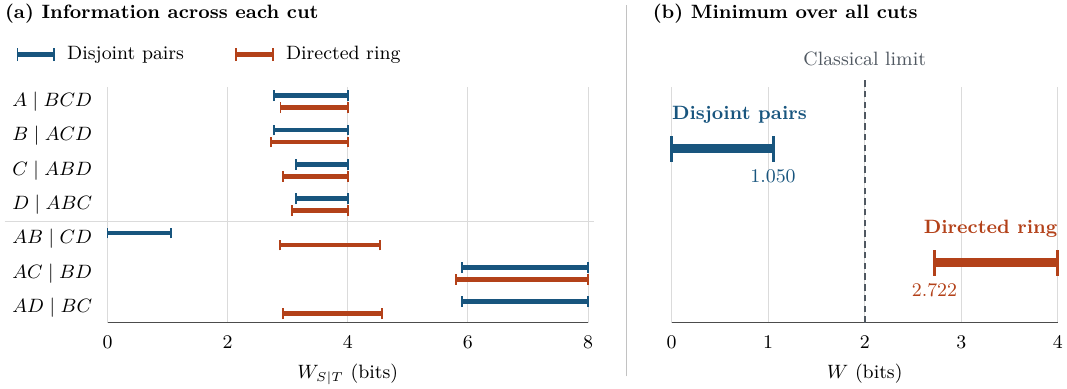}\par\vspace{\baselineskip}
  \caption{\textbf{Experimental bounds on integrated information on IBM Kingston.} (a) Each horizontal interval gives simultaneous 95\% bounds for one partition, with the disjoint pairs above the ring in each row. Isolating any one site gives more than two bits in both networks. The upper limit for the disjoint pairs falls below two bits only for $AB\mid CD$. (b) Taking the smallest lower and upper endpoints separately bounds the network witness $W$. The dashed line is the classical limit for the minimum with one bit per site. Individual balanced cuts can exceed two bits even classically. The widths reflect both finite sampling and the incomplete information available from two bases.}
  \label{fig:four-bounds}
\end{figure*}
\textbf{Quantum network results.}
We performed a total of 262,144 individual circuit executions (shots) on the IBM Kingston quantum processor for the four-site experiments, including preliminary tests, hardware screening and independent confirmation. We screened eight groups of four physical qubits and selected one group for confirmation. We prepared and measured each of the 16 possible input states in each of the two complementary bases, with 2,048 repetitions per setting for the ring and 1,024 for the disjoint pairs.\\
Of the 131,072 independent confirmation trials, 98,304 contributed to the bounds in Fig.~\ref{fig:four-bounds} and 32,768 served as identity controls. The mean mismatch rates were 1.49\% for the pairs and 1.69\% for the ring. For every route in both networks, the lower limit on the mutual information between its reference and destination exceeded 1.67 bits.\\
%
%If we had isolated only one site at a time, both networks would have appeared to exceed two bits. The distinction emerges when we allow two sites on either side of the cut. The pairs, $AB\mid CD$ gave an upper limit of 1.050 bits. The smallest lower limit for the ring came from $B\mid ACD$.
%
We obtained the following simultaneous 95\% bounds in bits.
\begin{equation}
 \label{eq:kingston-four}
 \boxed{W_{\rm pairs}\leq 1.050,\qquad W_{\rm ring}\geq 2.722.}
\end{equation}
The lower confidence limit on $W_{\rm ring}-W_{\rm pairs}$ was 1.673 bits, calculated before rounding. Both networks transmitted quantum information along every network connection but only the ring exceeded the two-bit threshold across every bipartition.\\
These results demonstrate that the presence of quantum channels, even when quantum information is reliably transmitted along every connection, does not imply that the system as a whole exhibits integrated information beyond classical limits. A quantum enhancement of integrated information requires that these quantum resources are exploited collectively, in a manner that depends on how information is distributed across the network. The distinction between the two networks therefore lies in how quantum information is integrated, rather than in whether quantum information is transmitted.\\

%The inference assumes trusted preparation and local readout, a fixed update for each configuration and no separate signal telling the network which word or basis we chose. The confidence limits account for sampling uncertainty under these assumptions (Supplementary Section~\ref{supp:four-hardware}). If we followed the carriers and renamed the outputs accordingly, both ideal permutations would become identities. The result concerns integration at fixed ports. It does not establish that the carriers had to interact~\cite{Wang2003}.

\section*{Testing information integration in a biological network}

Repeating the quantum processor experiment in a living neural network would first require a means of transferring a prepared quantum state into a living cell. We would then need to establish whether the cell can transmit that state to another cell while preserving the relative phase between the components of a superposition. The physical mechanisms and operating conditions that might enable such processes in neurons remain to be identified and indeed more generally, establishing whether living systems exploit quantum coherence to perform biologically relevant functions constitutes one of the central endeavours of quantum biology.\\
The electrical recordings analysed here cannot establish whether the network exceeds the classical limit on integrated information. They do, however, allow us to explore how our framework applies to a living system and to ask whether the additional predictive information gained by observing two neurons together can distinguish between two mechanisms that produce similar alternating bursts in the same circuit.\\
This question echoes a central observation from our quantum hardware experiment, i.e. similar observable behaviour need not imply equivalent information integration. There, two networks exhibiting similar integrated information across partitions that isolated individual sites displayed markedly different levels of integration when all possible partitions were considered. Here, we ask whether two biological networks exhibiting apparently similar collective dynamics can likewise be distinguished by the way in which they integrate information. \\
Morozova \textit{et al.} used a dynamic clamp to connect two crab neurons through
reciprocal inhibitory synapses~\cite{Morozova2022,GMdata}. By changing the
threshold for synaptic activation they could favour either of two mechanisms (\emph{release} and \emph{escape})
without changing the connections.  In \emph{release}, the
active cell falls below the synaptic threshold, freeing its partner to fire. In \emph{escape}, the inhibited cell recovers sufficiently to inhibit its active partner.\\ 
We divided each 20~s recording into 400 bins of 50~ms, assigning a 1 to a cell
if it fired at least once in a bin and a 0 otherwise. We then read the
recording as a sequence of two-bit words and count occurrences, for example, of $01$
following $10$. Counting all 399 transitions between adjacent bins gives a
$4\times4$ table. We divide the counts by 399 and use the joint distribution
in all three terms of Eq.~\eqref{eq:cut-loss}. We refer to  \(W_{\rm obs}\) as the spike score. This quantifies, in bits, how much additional information we gain about the future firing activity of the two neurons by observing their present activity jointly, over and above the sum of the information each neuron provides about its own future activity.\\
\begin{figure*}[tbp]
  \centering
  \includegraphics[width=\textwidth]{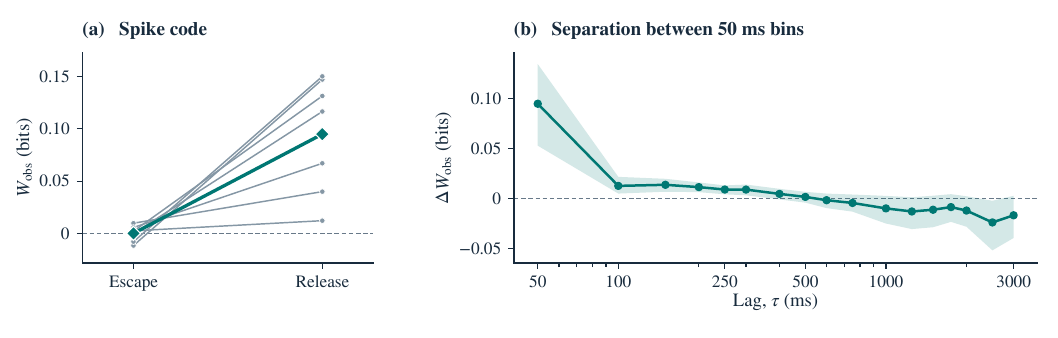}
  \caption{Distinguishing two mechanisms of alternating activity in the same circuit.
    (a) Each grey line joins the mean spike scores for one preparation at matched
    conductances. Diamonds give the means across seven preparations for adjacent 50~ms bins.
    (b) Mean paired difference $\Delta W_{\rm obs}=W_{\rm obs}^{\rm release}-W_{\rm obs}^{\rm escape}$
    as a function of the time $\tau$ between the starts of two 50~ms bins. The first point
    is the difference between the diamonds in (a). Shading gives pointwise 95\% bootstrap
    intervals across preparations. Dashed lines mark zero. We analysed recordings from
    Morozova \textit{et al.}~\cite{Morozova2022,GMdata}.}
  \label{fig:morozova-w}
\end{figure*}

We matched 261 conductance settings between escape and release. In all seven
preparations we found a higher mean spike score in release
(Fig.~\ref{fig:morozova-w}(a)). The mean rose from 0.0002 bits in escape (i.e. observing the neurons together provides almost no additional predictive information about the next 50~ms) to
0.0949 bits in release (i.e. observing the neurons together does provide additional information about their future firing activity).\\% In release we gained information about the next 50~ms by considering the neurons together. In escape, the two cells predicting their own activity could between them account for almost as much information as the pair.
The recordings and $W_{\rm obs}$ therefore let us distinguish two mechanisms that produce similar rhythms. If two systems agreed on the entire transition table and on how often each input occurred, they would give exactly the same $W_{\rm obs}$.\\
We then ask how far ahead in the future we can still predict firing patterns by keeping the bin width at 50~ms and increasing the time between the starts of the bins (Fig.~\ref{fig:morozova-w}(b)).
The mean difference fell from 0.0947 bits at 50~ms to 0.0128 bits at 100~ms
and 0.0018 bits at 500~ms. At 1~s, the difference changed sign becoming negative, although
both mean scores were still positive.\\
%
%The distinction was clearest from one bin to the next. Firing rates also affect the score (Supplementary Information~\ref{supp:recordings}), so $W_{\rm obs}$ alone cannot tell us what triggered an individual switch.
%
\textit{Negative integrated information.} In deriving our witness, we assumed that the inputs to the network were statistically independent and this allowed to conclude that $W$ should be non-negative. In a freely evolving biological network, however, the activity of one neuron may already provide information about the activity of another.\\
We can see this directly by analysing the same recordings using the mean membrane voltage within each time bin. We assign a 1 whenever the voltage exceeds the median for that neuron and a 0 otherwise. In one of the escape recordings, only two, 01 and 10, of the four possible input states (00, 01, 10, 11) were observed. Knowledge of either neuron was therefore sufficient to determine the state of both.\\
When we calculate the integrated information, this redundancy causes the same predictive information to be subtracted twice, resulting in a negative score. Negative values therefore reveal a violation of the independent-input assumption and illustrate the importance of distinguishing information integration measured through controlled interventions from that inferred through passive observations.\\
%
%\textit{A note on input-state versus conditional independence:} In deriving the non-negativity of $W_{A\mid B}$ we assumed that the inputs were prepared independently, so $P(A,B)=P(A)P(B)$. Here, knowing the state of one cell told us the state of the other before we even tried to predict the next time step. The negative $W_{\rm obs}$ reflects this redundancy in the recordings (Supplementary Information~\ref{supp:recordings}).\\
% Conditional independence in Eq.~\eqref{eq:conditional-independence} poses a different limitation, i.e. if we repeatedly prepare the \emph{same} input, the outputs should fluctuate independently. In this work, as discussed above, we deliberately allowed correlated fluctuations, as in the shared flip of Eq.~\eqref{eq:shared-flip}. \\ %A negative $W_{\rm obs}$ tells us the recorded inputs were dependent. It cannot tell us whether the outputs are conditionally independent.\\
%
%\textit{What would we measure next?} What would the pair have done had we prepared $00$ or $11$? No amount of reweighting can answer this if neither occurred. For a classical channel measurement we would prepare the two cells independently, choosing each state with equal probability, and measure their joint response one step later. Even with all four rows filled in, a binary two-site table can give us at most two bits of joint predictive information.
%
 %This is precisely where the second measurement basis made a difference in the artificial network.
%
\textbf{Towards a quantum measurement in living systems.}
We can ask what the biological equivalent would be of changing from $Z$ to $X$, as done in the quantum hardware experiment. When we replaced spikes by mean voltages we changed how we analysed a recording. To change basis we would have to intervene before making the recording, while the relative phase was still accessible.\\
%
%Figure~\ref{fig:neural-bases} in the Supplementary Information illustrates the distinction. Two model channels agree on one possible completion of the recorded transition table in $Z$, yet give $W_{\rm Q}=1.922$ and $3.910$ bits. They make different predictions in $X$. Neither value is an estimate of quantum integrated information in the neurons.\\
%
\textit{Can a single pathway preserve phase?}
Imagine sending one photon of a polarisation-entangled pair to a receptor at site \(A\) and keeping its partner as a reference, \(R_A\). We assume that the receptor maps horizontal and vertical polarisation onto two different molecular states. After a chosen delay, we would ask whether an excitation retrieved at the same site, \(A'\), still shares the reference photon's correlations in both the horizontal/vertical and diagonal/anti-diagonal bases. A natural extension would then be to retrieve the excitation at a spatially distinct site, \(B'\), for example in a neighbouring cell. This would establish whether quantum information can survive transmission along a biological pathway.\\
We could also prepare the four polarisations directly and ask how often the state recovered at $B$ gives the correct answer in its preparation basis. For equally likely inputs and a calibrated, trace-preserving qubit channel, a lower confidence limit above 75\% for the mean success probability would rule out a measure-and-prepare channel on this path (Supplementary Section~\ref{supp:interface}). An electrode could record the final response if we had a way to select the measurement basis before the molecular excitation was amplified into a current.\\
All of this could be possible in the future using optogenetics. 
In the retina, absorption of a single photon by melanopsin can alter the firing
rate of a ganglion cell~\cite{Do2009Melanopsin}. Expressing vertebrate rhodopsin
in retinal bipolar cells allows us to exploit biochemical amplification
and responses have been observed at light levels two to three orders of magnitude
below those required with channelrhodopsin~\cite{Gaub2015Rhodopsin}. There is
also evidence that the phase of the exciting light can matter. In a separate
experiment, changing the spectral phase of ultrashort laser pulses during
two-photon excitation of channelrhodopsin-2 altered both the photocurrent and
the firing pattern of neurons in brain tissue~\cite{Paul2017}.\\
What we still do not know is whether the relative phase of a single photon's
quantum state survives absorption long enough for us to probe it in complementary
bases. For an optogenetic test of $W$, this leaves us with the practical open question of whether \emph{we can identify a biological
photoreceptor system that combines single-photon sensitivity, coherent access to at least two molecular excitation pathways, and subsequent biochemical amplification into a measurable electrophysiological response.}\\
We would also have to account for the trials in which we detect nothing.
For example, the single-photon detection efficiency measured in individual
retinal rod cells is about 29\%~\cite{Phan2014}. Even if every successful
transfer preserved the state perfectly, we might still fail to exceed the
unconditional fidelity bound. We would have to include missed events in the test or herald successful transfer independently of the measurement settings.\\ % A fidelity calculated on such heralded trials describes only the successful transfers.
%
%\textit{From one pathway to a network:}
%
%A successful transfer from $A$ to $A'$ would already be of biological interest. To test $W$ we would have to excite two sites independently during the same update.% For an exchange between two sites we could use the four error rates in Supplementary Eq.~\eqref{eq:preservation}. For an unknown two-qubit update, we could instead vary the preparation and readout bases ($X,Y,Z$) independently at both sites and reconstruct the joint state in Eq.~\eqref{eq:choi-loss} (Supplementary Section~\ref{supp:statistics}).
%We would also need to show that the signal passed through the proposed biological pathway. Light could bypass the cells, and a dynamic clamp provides a separate electrical route. We would compare with an optical bypass and with a matched preparation lacking the neural connection (Supplementary Section~\ref{supp:neural-pathway}). Only then could we ask whether perturbing the carrier changed both $W$ and a biological function, while controlling for heating, attenuation and changes in excitability.

\section*{Discussion and conclusions}

%\subsection*{What does integration tell us beyond transmission?}
We have proposed a framework inspired by integrated information theory that quantifies how much more information a system retains as a whole than its constituent parts retain separately. Whilst IIT4.0 requires a complete description of the system's transition probabilities and assumes conditional independence of its constituent units given their preceding joint state, our approach retains the minimisation over all bipartitions but purposely relaxes conditional independence and allows us to establish bounds on integrated information without reconstructing  the complete cause–effect structure of the network.\\
A central result of this work is that our measure of integrated information, \(W\), exhibits a natural classical upper bound that is independent of network size and connectivity. A violation of this bound establishes that the system integrates information in a manner that cannot be attained by any classical mechanism with equivalent local information resources.
Crucially, this distinction concerns the physical limits of information integration itself, and goes beyond establishing the presence of quantum processes within the system.\\
The definition of the metric proposed here can be summarised as
\[
W=\min_{S\mid T}
\left[
I(ST:S'T')-I(S:S')-I(T:T')
\right],
\]
where $S$ and $T$ are the two parts of a bipartition of the network. For \(N\) sites, there are \(2^{N-1}-1\) distinct non-trivial bipartitions.
Our approach retains the minimisation over these bipartitions and therefore does not, in general, eliminate the combinatorial complexity associated with evaluating integrated information. However, establishing a violation of the classical bound does not require determining the exact value of integrated information. For example, in a directed ring of arbitrary size, every bipartition necessarily interrupts at least two routes. A lower bound on integrated information can therefore be obtained directly from the two weakest route contributions, without explicitly evaluating any of the exponentially many possible bipartitions.\\
We experimentally implement two simple 4-qubit networks on quantum hardware  and show that had we asked only whether each route preserved quantum information, we would have reached the same conclusion for both networks. Yet, only the ring exceeded the classical limit on four-site integration. Our conclusion therefore is that \emph{a quantum system may exploit quantum resources to preserve information without exploiting those resources to achieve globally integrated information beyond classical limits.}\\
\textbf{Quantum integration matters for function.}\\
Quantum processes have been proposed to occur within living systems, including the brain. The key hypothesis is that these quantum processes could preserve quantum information and potentially contribute to biological function. However, the key point shown here is that even in the presence of these quantum processes, the global integrated information can still remain within classical limits. The four-site experiment indeed suggests a question that evidence of quantum coherence in individual neurons or cells alone would not be able to answer:
\begin{quote}
\itshape Does a biological network exploit quantum mechanics to integrate information in a way that would be impossible for any classical network with equivalent local resources?
\end{quote}
The requirement of \emph{equivalent local resources} plays an important role for experiments. In the crab recordings, encoding each neuron as silent or firing distinguished escape from release most clearly over 50~ms. This choice gave us one bit per observation. It did not establish that the neuron had only two accessible states. Allowing four classical states per site would already raise the bound to four bits. A biological test must therefore identify the physical carrier, verify its local dimension and specify the sites and time step~\cite{Markovic2020}.\\
A violation would establish what the network can do. To establish what the organism uses it for, we would then also need to connect the excess integration to a biological function. Consider a circuit that generates an alternating rhythm. Could we reversibly disrupt coherence in the proposed carrier while keeping individual firing rates and local transmission comparable? We could then ask whether the excess above the classical bound and the stability of the rhythm decline and recover together. Controls for heating, excitability and signal strength would help distinguish these effects. A further test would ask whether restoring integration rescues the rhythm while the original perturbation remains in place.\\
The same questions apply to artificial systems, including physical neural networks and quantum computers. Can a device integrate information beyond the classical limit for its local resources? Does that ability improve its performance on a specific task? An ideal cyclic shift already achieves $W=4$ bits, so a large value alone establishes neither computational complexity nor a speed advantage. A useful experiment would compare implementations of the same task with similar fidelity on individual routes but different values of $W$, and test whether suppressing and restoring the excess integration changes task accuracy.\\
\textbf{Implications for integrated information theory and consciousness.}
On a more speculative note and, recalling that IIT itself was originally proposed as a theory of consciousness, a further question is whether a violation for $W$ implies one for the structure-integrated information $\Phi$ of IIT 4.0. That theory selects a directional partition and constructs $\Phi$ from distinctions and relations~\cite{Albantakis2023IIT,Marshall2023,Zaeemzadeh2024}. Answering the question would require a quantum definition of these structures and a classical bound for the same resources.\\
What, if anything, might this tell us about consciousness? In weak IIT the
relationship between information dynamics and conscious experience is an
empirical question~\cite{Mediano2022}. An information measure could track some
aspect of experience without our having to identify experience with information
integration itself. It is in this sense that we put forward the following
hypothesis:
\begin{quote}
  \itshape The space of physically realisable information integration relevant to consciousness may be larger than that accessible to classical systems.
\end{quote}
%
%In advancing this hypothesis, we make no commitment to a quantum explanation of consciousness. 
Proposals concerning the nature of consciousness include quantum models involving microtubules~\cite{HameroffPenrose1996a,HameroffPenrose1996b}, non-physicalist accounts~\cite{Chalmers2003} and arguments that consciousness may require specific properties of living systems~\cite{Seth2026Biological,Jablonka2026}. The diversity of theories of consciousness~\cite{SethBayne2022,kuhn} highlights the need for experimental tools that allow us to investigate these questions without presupposing their answers.
The framework proposed here possesses several desirable properties in this respect. It is substrate-independent, in the sense that it assigns no privileged status to any particular physical implementation. Its classical bound is independent of network size and connectivity and violations can, in principle, be established without reconstructing the complete internal dynamics of the system. It therefore provides a means of investigating whether a given physical system exploits forms of information integration that lie beyond the capabilities of classical systems with equivalent local resources.
A violation of the classical bound would neither establish a quantum origin of consciousness nor directly support any particular theory of consciousness. It would, however, provide an empirical basis for investigating whether the distinction between classical and quantum information integration has functional consequences for biological and artificial systems alike. More generally, before asking whether quantum mechanics is necessary to explain a particular function, be it biological or computational, we might first establish whether the physical system performing that function integrates information in ways that require quantum mechanics.\\
%
%Suppose we could simulate a system so well that, for every stimulus we tried, the simulation and the original gave the same report. Suppose, however, that we could distinguish the two by probing how they preserve phase. Would the simulation also have to reproduce this aspect of the dynamics to reproduce the experience? We would first have to establish that the relevant dynamics occur in the system. We could then ask whether knowing the outcome of the complementary measurements improved our predictions of independently reported experience, once we had accounted for classical complexity. A larger $W$ alone gives us no reason to attribute more consciousness to one system than to another. The following questions concern systems whose classical behaviour agrees for the inputs and readouts we have specified.
%
%\begin{enumerate}
 % \item Could quantum systems exhibit qualitatively different forms of information integration?
 % \item Could classical measures of complexity systematically underestimate integration in systems with quantum dynamics?
 % \item Could two systems exhibiting identical classical behaviour nevertheless differ in physical properties relevant to consciousness?
 % \item Does substrate independence of consciousness require equivalence at the level of quantum information dynamics?
%\end{enumerate}

\section*{Acknowledgements}
D.F. acknowledges financial support from the Royal Academy of Engineering Chair in Emerging Technologies scheme.\\
Use of AI.  The research questions posed here, the strategy and the approach were conceived and initiated in 2024. The results presented here are the fruit of a three-week collaboration with GPT-6.3 Astra (OpenAI) in December 2026 that allowed to bring the work to conclusion. The main text is the author's own words, whilst the supplementary material was drafted by Astra 6.3. The author takes full responsibility for the content and conclusions of this work.

% ----------------------------------------------------------------------
% References
% ----------------------------------------------------------------------
%\clearpage
\twocolumngrid
\renewcommand{\bibsection}{\section*{References}}
\renewcommand{\bibfont}{\fontsize{8.5}{10}\selectfont}
\bibliographystyle{apsrev4-2}
\bibliography{Quantum_IIT_references}

% ----------------------------------------------------------------------
% Supplementary information
% ----------------------------------------------------------------------
\onecolumngrid
\clearpage
\setcounter{secnumdepth}{2}
\setcounter{section}{0}
\renewcommand{\thesection}{S\arabic{section}}
\renewcommand{\thesubsection}{\thesection.\arabic{subsection}}
\renewcommand{\theHsection}{S.\arabic{section}}
\renewcommand{\theHsubsection}{\theHsection.\arabic{subsection}}
\setcounter{equation}{0}
\setcounter{figure}{0}
\setcounter{table}{0}
\renewcommand{\theequation}{S\arabic{equation}}
\renewcommand{\thefigure}{S\arabic{figure}}
\renewcommand{\thetable}{S\arabic{table}}
\renewcommand{\theHequation}{S.\arabic{equation}}
\renewcommand{\theHfigure}{S.\arabic{figure}}
\renewcommand{\theHtable}{S.\arabic{table}}
\begin{center}
  \large\bfseries Supplementary information
\end{center}

\setlength{\tabcolsep}{6pt}
\renewcommand{\arraystretch}{1.04}
% Retain the numbering of the shared bibliography when reorganising the supplement.
\nocite{McQueen2026,Araki1970,Choi1975,Rivas2015,Postler2018,Guehne2009,Hoeffding1963,Macchiavello2013,Hofmann2005,Aaronson2014,Tononi2014,AaronsonExchange2014,Wang2003,Devetak2005,Macchiavello2016,Horodecki2003,Mediano2019Comparison,Alvarez2025,Landes2024,Mirhosseini2020}

\section{Integrated information and the physical implementation of computation.}

Integrated Information Theory (IIT), originally proposed by Tononi and colleagues as a theory of consciousness, starts from two seemingly simple observations. Our conscious experiences are both informative and integrated. When we look at a familiar face, for example, we distinguish it from countless other possible faces. We also perceive its individual features, their spatial relationships and the expression they collectively convey as a single, unified experience. IIT proposes that these properties of experience must be reflected in the physical organisation of the system giving rise to them.

The central idea is that the individual components of a physical system can collectively possess causal properties that cannot be accounted for by considering the components independently. The state of a neuron, for example, influences the future states of other neurons whilst being influenced by their activity in return. To understand the extent to which a network is integrated, we can therefore ask what would be lost if we were to divide the network into independent parts. The greater the loss, even for the division that disrupts the system the least, the more integrated the system is.

An important distinction emerges here between two different perspectives on the relationship between computation and consciousness, recently discussed by Chandaria et al. (2026). According to computational functionalism, consciousness depends on the computational organisation of a system. A sufficiently accurate software implementation of the relevant computational processes of a human brain could therefore, in principle, reproduce its conscious experience, irrespective of the hardware on which the software operates.

IIT adopts a different perspective, which Chandaria et al. describe as intrinsic causal-structure functionalism. According to this view, what matters is how the physical components of a system actually influence and constrain one another. Consider, for example, a network of reciprocally connected neurons. A conventional computer can simulate these interactions by sequentially calculating and updating the state of each neuron. However, the physical interactions between the transistors executing these calculations may bear little resemblance to the reciprocal causal interactions between the neurons being simulated. The simulation can faithfully reproduce the dynamics of the neuronal network without necessarily reproducing its intrinsic causal structure.

Importantly, this perspective does not preclude artificial systems from exhibiting the same properties as biological systems. A suitably designed silicon-based network could, in principle, reproduce the intrinsic causal organisation of a biological network. The distinction lies in what must be physically realised for the two systems to be considered equivalent.

\section{A very short guide to integrated information theory.}

When we see a red apple, we can distinguish its colour from its shape, yet we experience them together. Integrated information theory (IIT) asks what physical properties could account for this unity. Its central proposal is that the system underlying an experience must have causal powers that its parts cannot account for independently. What does it mean to measure this irreducibility?\\
In the following we provide a bare-minimum summary of some key aspects of IIT formulations, so as to provide some additional high-level context. 

\medskip
\noindent\textbf{IIT 2.0. What does the present tell us about the past?}
Imagine starting a network in each possible state equally often and letting it evolve for one step. Given its present state $x$, how likely is each previous state $X^-$? Compare the answer for the whole network with the answer obtained by letting each part $M$ infer its own past from its own present, averaging over inputs from the rest~\cite{Balduzzi2008}. At the minimum information partition $P^*$,
\[
 \Phi_{2.0}(x)=D_{\rm KL}\!\left[p(X^-\mid x)\,\bigg\|\,\prod_{M\in P^*}p(X^-_M\mid x_M)\right].
\]
The product combines the parts' separate estimates. The Kullback--Leibler divergence measures the discrepancy in bits and vanishes when the estimates reproduce the full distribution. IIT 2.0 selects the partition using a normalised score to avoid favouring very small parts, then reports the raw value at that partition. If the whole system is selected as a single part, the comparison is with the uniform prior.

\medskip
\noindent\textbf{IIT 3.0. Which causes and effects make up the whole?}
Each subset of units in its present state is a candidate \emph{mechanism}. How does it constrain possible past and future states? Which constraints disappear if we divide the mechanism? Its maximally irreducible cause and effect together define a \emph{concept}. The concepts form a structure. IIT 3.0 cuts connections in one direction across a partition, replaces the severed inputs with independent noise and measures how much this structure changes. The least disruptive cut determines $\Phi$~\cite{Oizumi2014}.

\medskip
\noindent\textbf{IIT 4.0. Which units belong together?}
System integrated information $\varphi_s$ measures how irreducibly a candidate system specifies its own cause and effect. Maximising $\varphi_s$ among overlapping candidates identifies a \emph{complex}~\cite{Marshall2023}. Within it, a \emph{distinction} specifies a particular irreducible cause and effect. A \emph{relation} links distinctions whose causes or effects specify the same state of one or more shared units. The sum of their individual contributions, measured in intrinsic bits, gives the structure integrated information~\cite{Albantakis2023IIT}
\[
 \Phi_{4.0}=\sum_{\text{distinctions }d}\varphi_d+\sum_{\text{relations }r}\varphi_r .
\]
Thus $\varphi_s$ helps select the system and $\Phi_{4.0}$ quantifies the structure it specifies.

\medskip
\noindent\textbf{What can we measure in practice?}
For a chosen set of units and time step, IIT 3.0 and 4.0 assume that the full present state suffices to predict the next and that the units' next states are conditionally independent given the present. An unseen common input can violate this independence. Even a small network poses a challenge. One needs responses to interventions across $2^n$ possible states of $n$ binary units, followed by a search over subsets and partitions~\cite{Mayner2018PyPhi}.

{Leung \textit{et al.}} \cite{fly} applied IIT 3.0 to fruit fly brain recordings. They analysed all 1,365 groups of four channels drawn from 15 and found lower system integrated information under anaesthesia. These estimates describe four-channel models inferred from observed transitions. Inferring transitions from recordings can miss states that an intervention would reveal.

\medskip
\noindent\textbf{The Aaronson--Tononi debate.}
In 2014 Scott Aaronson argued that simple networks of logic gates could score arbitrarily highly under the measure he analysed. Should we then attribute rich experiences to such networks? Giulio Tononi replied that a suitably connected physical grid could indeed support a structured spatial experience, even without intelligent behaviour~\cite{Aaronson2014,Tononi2014,AaronsonExchange2014}.

Aaronson also observed that, for his deterministic update, a cut isolating one site with $d$ states contributes at most $\log_2 d$ bits in each direction~\cite{Aaronson2014}. How could the score exceed $2\log_2 d$? He divided each cut score by the number of sites on its smaller side, minimised that ratio and reported the raw score at the selected cut. This can favour a larger cut. The witness $W$ uses a different measure and minimises the raw score directly, so the one-site ceiling bounds its classical minimum. The argument places no such bound on IIT 4.0's $\Phi$.

%\clearpage

\section{What does the two-bit exchange measure?}\label{supp:tutorial}

For a fixed cut, one observer sees $A'$ and the other sees $B'$. How much better can they infer the input if they pool their observations? Write $Y=A'B'$. Averaging the log ratio of the joint and separate estimates over the observed input--output pairs gives~\cite{Balduzzi2008,Barrett2011}
\begin{equation}
\label{eq:posterior}
\begin{aligned}
 \mathbb{E}_{Y}D_{\rm KL}\!\left[P(AB\mid Y)\,\|\,P(A\mid A')P(B\mid B')\right]
 &=H(A\mid A')+H(B\mid B')-H(AB\mid Y)\\
 &=W_{A\mid B}+I(A:B).
\end{aligned}
\end{equation}
The first equality follows by averaging the three log probabilities separately. The second follows by expanding the mutual informations in Eq.~\eqref{eq:cut-loss}. The divergence is non-negative. Independent inputs therefore guarantee $W_{A\mid B}\geq0$ even when the outputs share noise. Section~\ref{supp:recordings} shows what changes for recorded activity.

Consider a classical exchange with independent, uniform inputs. Seeing $01$ fixes the past as $10$. Each observer alone assigns probability $1/2$ to the correct value of their own past bit. The log ratio is $\log_2(1/(1/4))=2$ bits for every output, so $W=2$ bits. The same example illustrates why the version of integrated information matters.

\textit{IIT 2.0.} The split and the whole-system candidate each give two bits of effective information. Their normalised scores are $2/1$ and $2/2$, respectively. Selecting the smaller ratio and reporting the corresponding raw value gives $\Phi_2(01)=2$ bits~\cite{Balduzzi2008}. Our witness $W$ averages over outputs at each cut and minimises the raw averages.

\textit{IIT 3.0 and 4.0.} IIT 3.0 compares the cause--effect structures before and after partitioning~\cite{Oizumi2014}. IIT 4.0 distinguishes system integrated information $\varphi_s$ from structure integrated information $\Phi$~\cite{Albantakis2023IIT,Marshall2023}. For exchange, cutting one direction reduces the transition probability from 1 to $1/2$, and cutting both reduces it to $1/4$. The reverse transition is identical. The normalised values $1/1$ and $2/2$ tie, so the larger raw value gives $\varphi_s=2$ intrinsic bits (ibits).

Each present bit fixes the other bit in both the past and the future. This gives two distinctions, each worth one ibit, each with a self-relation worth one ibit~\cite[Appendix B]{McQueen2026}. The copying operations separate, so there is no joint distinction. The two distinctions specify different units and have no mutual relation. Thus $\Phi=4$ ibits for this \emph{classical} exchange. This count of distinctions and relations is different from the four bits of $W$ for a coherent qubit exchange.

\section{Shared noise and the local dimension bound}\label{supp:shared-noise}

Let two independent fair bits each flip with probability $1/2$. With independent flips the outputs retain nothing about the inputs. With the same random flip at both sites, either output alone still retains nothing, but their parity reproduces the input parity exactly. Each output word leaves two equally likely input words, giving $W=2-1=1$ bit. Neither site needs to influence the other. The bound below allows both noise models.

\subsection{How much can one site add?}\label{supp:one-site-proof}

Isolate site $A$ and call the remaining sites $B$. Add first the input $A$ and then the output $A'$ to $I(B:B')$. The chain rule gives
\begin{align}
 I(AB:B')&=I(B:B')+I(A:B'\mid B),\nonumber\\
 I(AB:A'B')&=I(AB:B')+I(AB:A'\mid B'),\nonumber\\
 W_{A\mid B}&=I(A:B'\mid B)+I(AB:A'\mid B')-I(A:A').\label{eq:increments}
\end{align}
Classically, $I(A:B'\mid B)=H(A\mid B)-H(A\mid BB')\leq H(A)$, since conditional entropy lies between zero and the marginal entropy. The same argument bounds the second increment by $H(A')$. Dropping the final subtraction gives Eq.~\eqref{eq:single-site}.

For quantum inputs replace $A,B$ by $R_A,R_B$ and $H$ by the von Neumann entropy $S$. Subadditivity and the Araki--Lieb inequality give $-S(U)\leq S(U\mid V)\leq S(U)$~\cite{Araki1970}. The two increments are therefore at most $2S(R_A)$ and $2S(A')$. For local dimension $d$ each marginal entropy is at most $\log_2 d$. The minimum over cuts cannot exceed this one cut, giving $2\log_2 d$ classically and $4\log_2 d$ quantum mechanically.

\subsection{How can we test a reference without storing it?}\label{supp:quantum-record}

Apply the network to one half of each independent pair $(\ket{00}+\ket{11})/\sqrt{2}$. The references and outputs form the normalised Choi state~\cite{Choi1975}. Expanding the entropies in Eq.~\eqref{eq:choi-loss} gives
\[
 W_{A\mid B}=I_{\rm Q}(R_A A':R_B B')-I_{\rm Q}(A':B').
\]
Thus $W$ removes the correlations already present between outputs from the correlations between the two input--output records~\cite{Rivas2015,Postler2018}. Discarding the references locally cannot increase mutual information, so $W_{A\mid B}\geq0$.

Measuring a reference in a basis state $\ket{\psi}$ prepares its complex conjugate $\ket{\psi^*}$ on the corresponding input. The reference measurement commutes with the network operation. Both $Z$ and $X$ bases are real, so we can equivalently prepare their states directly and keep the labels. This requires the same channel for both bases, with no separate access to the labels or settings. Measuring only in $Z$ cannot distinguish a coherent exchange from measuring and resending each bit. Testing $X$ also probes preservation of the relative phase.

\section{Four-site experiment on IBM Kingston}\label{supp:four-hardware}

\subsection{From individual routes to the minimum over partitions}\label{supp:four-bounds}

Let $R_i$ denote the input reference at site $i$, $O_j$ the output at its intended destination $j=\pi(i)$, and $R$ and $O$ the complete sets of references and outputs. The direct preparation in Sec.~\ref{supp:quantum-record} gives the required correlations without four additional reference qubits.

Let $e_{iZ}$ and $e_{iX}$ denote the mismatch probabilities on the route from site $i$ in the two measurement bases. For example, the route $B\to C$ in the ring gave 684 mismatches in $Z$ and 674 in $X$, each out of 32,768 trials.

In either basis $b$, the entropy of the mismatch bit bounds the uncertainty of the input label given the measured destination. Retaining $O_j$ as a quantum memory can only reduce that uncertainty. The uncertainty relation with quantum memory~\cite{Berta2010} states that
$H(Z_i\mid O_j)+H(X_i\mid O_j)\geq1+S(R_i\mid O_j)$. Since $S(R_i)=1$, we obtain
\begin{equation}
 S(R_i\mid O_j)\leq u_i-1,\qquad
 I_{\rm Q}(R_i:O_j)\geq 2-u_i,\qquad
 u_i=h_2(e_{iZ})+h_2(e_{iX}).
 \label{eq:four-route-mi}
\end{equation}
Here $S(U\mid V)=S(UV)-S(V)$ and $h_2(p)=-p\log_2 p-(1-p)\log_2(1-p)$. The route denotes the destination against which we score each trial. The actual channel need not be a permutation or a product of four independent channels.

\textit{Lower bound.} For a partition $S\mid T$, expand Eq.~\eqref{eq:choi-loss} using the independence of $R_S$ and $R_T$. Suppressing the subscript Q, we obtain
\begin{equation}
 W_{S\mid T}= I(R_S:O_T\mid O_S)+I(R_T:O_S\mid O_T)
                   +I(R_S:R_T\mid O_SO_T).
 \label{eq:four-chain}
\end{equation}
Each term is non-negative. Expand the first term one reference at a time. For a route from $i\in S$ to $j\in T$, let $E$ contain $O_S$ and the references in $S$ already included in the expansion. Since $E$ and $O_j$ are disjoint, weak monotonicity gives $S(R_i\mid E)\geq -S(R_i\mid O_j)$. Strong subadditivity gives $S(R_i\mid E O_T)\leq S(R_i\mid O_j)$. Thus
\begin{equation}
 I(R_i:O_T\mid E)=S(R_i\mid E)-S(R_i\mid E O_T)
 \geq -2S(R_i\mid O_j)\geq 2-2u_i.
\end{equation}
The same argument applies in reverse to the second term. For a cut $S\mid T$, let $K$ contain the sources whose intended destinations lie on the other side. Keeping only positive contributions from these crossing routes gives
\begin{equation}
 \label{eq:route-cross}
 W_{S\mid T}\geq\sum_{i\in K}\max\{0,2-2u_i\}.
\end{equation}

\textit{Upper bound.} Expand $I(R_S:O_S)$ in the same order. Independence of the references implies $I(R_i:O_S\mid R_{<i})=I(R_i:O_SR_{<i})$, where $R_{<i}$ denotes the preceding references on this side. For an internal route this is at least $I(R_i:O_j)$ by discarding all systems except $O_j$ on the output side of the mutual information. The same holds for $T$. Since $I(R:O)\leq8$ bits, the upper limit follows by subtracting the internal contributions. If $s=\min(|S|,|T|)$, adding the smaller side's $s$ references and $s$ outputs can increase mutual information by at most $4s$ bits. Combining the two arguments gives
\begin{equation}
 W_{S\mid T}\leq \min\!\left\{4s,\,8-\sum_{i\notin K}(2-u_i)\right\}.
 \label{eq:four-internal}
\end{equation}
For the disjoint pairs, all four routes stay within their respective halves of $AB\mid CD$. The two halves together retain at least $\sum_i(2-u_i)$ of the eight possible bits. Equation~\eqref{eq:four-internal} therefore gives
\begin{equation}
 \label{eq:pairs-upper}
 W_{\rm pairs}\leq W_{AB\mid CD}\leq \sum_{i\in\{A,B,C,D\}}u_i .
\end{equation}
These inequalities allow errors on different routes to be correlated.

Applying the same chain rule to all four routes gives $I(R:O)\geq8-\sum_i u_i$. For a perfect permutation each route is one Bell pair in the Choi state. The bounds coincide at $2|K|$ bits. For noisy data, if $L_P\leq W_P\leq U_P$ simultaneously for every partition $P$, then $\min_P L_P\leq W\leq\min_P U_P$. The two minima may occur at different cuts.

\section{Two-qubit exchange with controlled dephasing}\label{supp:swap-test}

Alongside the 4-qubit implementation described in the main text, we also carried out tests on a simpler (but also less informative) 2 qubit system. These tests were carried out on the same IBM hardware as the 4 quibit study.\\
After a SWAP, flip the phase of each output independently with probability $p=(1-v)/2$. The $Z$ truth table is unchanged. Each reference and its opposite output now share a mixture of two orthogonal Bell states with probabilities $1-p$ and $p$. Each marginal has entropy one and the pair has entropy $h_2(p)$. The two routes are independent in this model, and neither reference is correlated with its own output. Hence
\begin{equation}
 W(v)=4-2h_2((1-v)/2).\label{eq:dephased-swap}
\end{equation}
To bound $W$ on the processor we need no noise model. Complementary measurements probe both labels and phase~\cite{Macchiavello2013,Hofmann2005}. Both routes cross the only cut, so Eq.~\eqref{eq:route-cross} implies
\begin{equation}
 W\geq\max\{0,4-2(u_A+u_B)\}.\label{eq:preservation}
\end{equation}

\begin{figure}[htbp]
 \centering
 \includegraphics[trim=2bp 2bp 2bp 2bp,width=\linewidth]{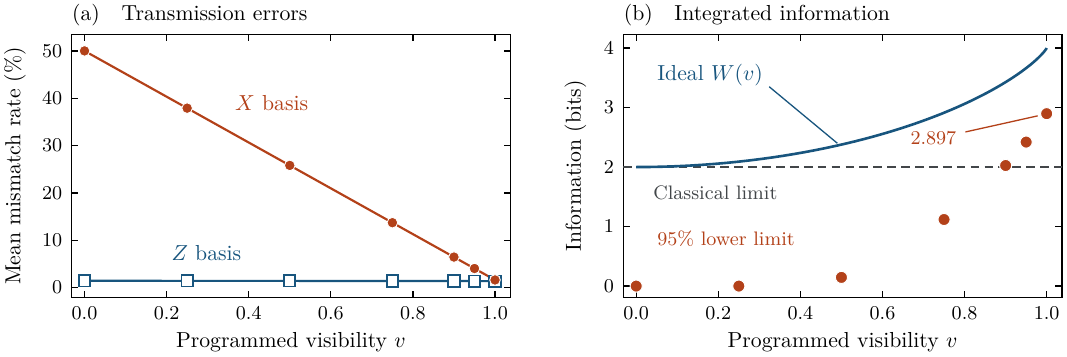}\par\vspace{\baselineskip}
 \caption{Two-qubit exchange on IBM Kingston. (a) Mean mismatch rate across the two routes. Each visibility uses a different mixture of the same four operations. (b) The curve is the ideal prediction from Eq.~\eqref{eq:dephased-swap}. Points are simultaneous 95\% lower limits from Eq.~\eqref{eq:preservation}. A limit below the dashed line is inconclusive.}
 \label{fig:dephased-swap}
\end{figure}

\textit{Acquisition.} We used qubits 122 and 123 with the hardware and compiler settings in Sec.~\ref{supp:four-acquisition}. The three controlled-NOT gates compiled to three $CZ$ gates and local rotations. We verified the same exchange in all 32 circuits (two bases, four words, four phase masks). Adding eight identity controls gave 40 circuits per block. Five blocks shuffled internally (seed 731201) with 500 shots per circuit gave 100,000 shots. We excluded a separate 20,480-shot pilot.

%\clearpage
\textit{Raw mismatches.} Each entry counts errors in 10,000 trials for the indicated input and basis. The mask specifies flips at $(A',B')$. Thus $01$ reverses the $X$ sign at the destination of $A$. Both routes were measured on each trial. Identity controls compare each input with its own output.
\begin{center}
\begin{tabular}{@{}lrrrr@{}}
\toprule
Operation & $AZ$ & $BZ$ & $AX$ & $BX$ \\
\midrule
SWAP, $00$ & 130 & 144 & 153 & 169 \\
SWAP, $01$ & 157 & 123 & 9841 & 162 \\
SWAP, $10$ & 135 & 177 & 152 & 9851 \\
SWAP, $11$ & 143 & 138 & 9834 & 9829 \\
\midrule
Identity & 36 & 71 & 47 & 82 \\
\bottomrule
\end{tabular}
\end{center}
For masks $00,01,10,11$ we used weights $(1-p)^2,p(1-p),p(1-p),p^2$, respectively. For Fig.~\ref{fig:dephased-swap}(a) we averaged the observed rates. For panel (b) we averaged the corresponding upper limits from Sec.~\ref{supp:four-confidence} \emph{before} capping at $1/2$ and evaluating the entropies. The same 16 limits cover every mixture simultaneously. The lower limits at $v=0.90,0.95,1$ were 2.026, 2.420 and 2.897 bits. The primary test was the unmodified exchange ($v=1$).

\section{Four-site implementation and choice of ports}\label{supp:four-acquisition}

On 22 December 2026 we used \texttt{ibm\_kingston}, Qiskit 2.6.3 and Qiskit IBM Runtime 0.53.0 (SamplerV2). We disabled routing and used optimisation level zero. We kept all shots in each confirmation, without readout correction, twirling or dynamical decoupling. The physical chain ran in the order $A,B,D,C$. The pairs map $(a,b,c,d)$ to $(b,a,d,c)$ and the logical ring maps them to $(d,a,b,c)$.
The initial 98,304 shots on ports $(91,98,110,111)$ gave $W_{\rm ring}\geq1.812$ and $W_{\rm pairs}\leq1.701$ bits. We shortened the circuit and screened new layouts. Neither the initial nor screening data entered the confirmation.

Write $H$ for a Hadamard and $CZ$ for a controlled phase flip. We implemented
\[
 V=CZ(H\otimes H)CZ(H\otimes H)CZ=(H\otimes H)\,\mathrm{SWAP}.
\]
For the pairs we applied Hadamards to all inputs, then $V_{AB}$ and $V_{CD}$ in parallel. For the ring we first applied Hadamards to $A,C$ and $V_{BD}$ to $B,D$, then the same parallel gates. Each state encounters two Hadamards which cancel. The compiled ring used nine $CZ$ gates and 14 single-qubit $\sqrt{X}$ pulses. We verified the unitary up to a global phase and checked each physical readout address.

We ranked paths by readout and gate errors, relaxation and coherence times, choosing eight disjoint paths. Each ring screen used two blocks, 16 words, two bases and 64 shots per setting (32,768 shots overall). We projected each path's error fractions to the planned confirmation size and ranked by the minimum projected lower limit, breaking ties by mean error then port order. Ports $(A,B,C,D)=(13,14,19,15)$ scored highest at 2.733 bits.

Confirmation job \texttt{dcl4up63bgfs73dr97u0} comprised four blocks. Each repeated all 16 words in both bases twice for the ring and once each for the pairs and identity. We shuffled within blocks (screen seed 221228, confirmation seed 221229). With 256 shots per circuit we obtained 65,536 ring shots, 32,768 pair shots and 32,768 controls.

\section{Four-site confirmation counts}\label{supp:four-counts}

Each shot contributes one comparison per source against its intended destination (Fig.~\ref{fig:four-sites}). Of 131,072 shots, 98,304 tested the networks and 32,768 tested the identity at the same ports.
\begin{center}
\centering
\begin{tabular}{@{}llrrrrr@{}}
\toprule
Network & Basis & Trials & $A$ & $B$ & $C$ & $D$ \\
\midrule
Disjoint pairs & $Z$ & 16,384 & 345 & 296 & 194 & 182\\
               & $X$ & 16,384 & 306 & 268 & 173 & 190\\
Directed ring  & $Z$ & 32,768 & 682 & 684 & 394 & 440\\
               & $X$ & 32,768 & 653 & 674 & 422 & 488\\
Identity       & $Z$ & 16,384 & 143 & 271 & 133 & 110\\
               & $X$ & 16,384 & 165 & 268 & 132 & 122\\
\bottomrule
\end{tabular}
\end{center}

%\clearpage
\section{Simultaneous confidence limits}\label{supp:four-confidence}

We treated the two experiments separately. The four-site comparison has 16 signal rates (two networks, four routes, two bases). The two-site control has 16 (four masks, two routes, two bases). Identity trials enter neither calculation. For each mismatch fraction $f$ in $n$ trials we solved for the one-sided upper limit $q\geq f$~\cite{Hoeffding1963},
\begin{equation}
 n\left[f\ln(f/q)+(1-f)\ln\!\big((1-f)/(1-q)\big)\right]=\ln(16/0.05).
\end{equation}
For independent trials this bounds the mean error across balanced inputs even if error probabilities differ by word. A union bound gives at least 95\% simultaneous coverage within each experiment. Routes measured together can have correlated errors. For each four-site rate we used $h_2(\min\{q,1/2\})$ in Eq.~\eqref{eq:four-route-mi}. All cuts, their minima and the difference use the same event, so selecting the weakest cut needs no further correction.

\section{Reproducing the four-site bounds}\label{supp:four-results}

The table gives simultaneous lower and upper limits for each cut in bits, rounded to three decimals. The last column is the classical ceiling for that \emph{cut}, obtained by treating its smaller side of $s$ sites as one site of dimension $2^s$ in Sec.~\ref{supp:one-site-proof}. The network ceiling is two bits.
\begin{center}
\begin{tabular}{@{}lccr@{}}
\toprule
Cut & Disjoint pairs & Directed ring & Classical ceiling\\
\midrule
$A\mid BCD$ & $[2.766,4]$ & $[2.880,4]$ & 2\\
$B\mid ACD$ & $[2.766,4]$ & $[2.722,4]$ & 2\\
$C\mid ABD$ & $[3.135,4]$ & $[2.916,4]$ & 2\\
$D\mid ABC$ & $[3.135,4]$ & $[3.074,4]$ & 2\\
$AB\mid CD$ & $[0,1.050]$ & $[2.872,4.538]$ & 4\\
$AC\mid BD$ & $[5.900,8]$ & $[5.797,8]$ & 4\\
$AD\mid BC$ & $[5.900,8]$ & $[2.924,4.564]$ & 4\\
\bottomrule
\end{tabular}
\end{center}

For the ring, the weakest lower limit occurs at $B\mid ACD$. Only $A\to B$ and $B\to C$ cross this cut. The counts $(682,653)$ and $(684,674)$ in $(Z,X)$ give upper limits of 0.317376 and 0.321411 bits on $u_A$ and $u_B$. Equation~\eqref{eq:route-cross} gives $4-2(0.317376+0.321411)=2.722426$ bits. For the pairs the smallest upper limit occurs at $AB\mid CD$, where Eq.~\eqref{eq:pairs-upper} gives 1.049823 bits. Subtracting before rounding gives a lower limit of 1.672603 bits on $W_{\rm ring}-W_{\rm pairs}$. The lower limits on $I(R:O)$ are 6.898 and 6.950 bits, respectively. Their proximity does not establish equality.

\section{Checks and scope of the comparison}\label{supp:checks}

The largest four-site identity error was 1.65\%. We compared mismatch counts across four blocks using a Pearson test for each network, source and basis. Among 24 tests including the identity, the smallest Bonferroni-adjusted $p$ was 0.738. These checks cannot establish stationarity. Coverage assumes stable updates, trusted preparations and readout, the stated local dimensions and no separate signal revealing the settings. The intervals do not account for systematic calibration errors, leakage or drift.

The partition rule matters when comparing measures of integration~\cite{Aaronson2014,Tononi2014,AaronsonExchange2014}. For the eight-site classical ring in the main text, the alternating cut gives eight bits and a singleton cut gives two. The latter attains the raw minimum. Port labels matter too. Following the carriers through a perfect permutation and relabelling the outputs would turn it into an identity with $W=0$. At fixed ports even a SWAP that preserves product states can attain $W=4$~\cite{Wang2003}. The test concerns one update. Quantum capacity concerns reliable transmission per use with coding across many uses~\cite{Devetak2005,Macchiavello2016}.

\section{Neural recordings and matched settings}\label{supp:windows}

We analysed the conductance sweeps underlying Fig.~3 of Morozova \textit{et al.}~\cite{Morozova2022,GMdata}. We retained seconds 5--25 of each setting, including silent traces. Of 980 entries, 175 were empty and 11 too short, leaving 794 windows. We matched both conductances between escape and release within each preparation. This gave 261 matches across seven preparations (21--49 per preparation). We averaged the paired differences within each preparation and then weighted the seven preparations equally.

\section{Constructing the spike and voltage scores}\label{supp:binning}

For spikes we smoothed the voltage over 1~ms and detected local maxima with height at least $-40$~mV and prominence at least 2~mV. We assigned a bin the value one if it contained at least one spike. For voltage we assigned one if the bin mean exceeded the median of that cell's bin means in the same window. All other bins scored zero.

For each window we counted transitions between the four words $00,01,10,11$. We divided by the total number of transitions and computed all three mutual informations in Eq.~\eqref{eq:cut-loss} from this table and its marginals, without pseudocounts. At 50~ms only 130 of 794 spike windows contained all four present words. Only 15, all in release, contained at least ten transitions from each word. These recordings therefore provide limited information about responses to independently prepared inputs.

\section{Lag dependence and uncertainty}\label{supp:lag}

For Fig.~\ref{fig:morozova-w}(b) the bin width stayed at 50~ms. At a start-to-start lag $\tau=k\times50$~ms we counted all $400-k$ pairs within each window, up to 3~s. We resampled the seven preparations with replacement 10,000 times, preserving the pairing. The intervals are pointwise bootstrap percentiles for release minus escape. All entries are in bits and were rounded after calculating the differences.
\begin{center}
\begin{tabular}{@{}llrrrr@{}}
\toprule
Observable & Lag & Escape & Release & Difference & 95\% interval\\
\midrule
Spikes & 50~ms & 0.0002 & 0.0949 & $+0.0947$ & $[0.0529,0.1343]$\\
Spikes & 1~s & 0.0230 & 0.0133 & $-0.0097$ & $[-0.0247,0.0028]$\\
Voltage & 50~ms & $-0.3669$ & $-0.5082$ & $-0.1412$ & $[-0.2065,-0.0749]$\\
\bottomrule
\end{tabular}
\end{center}
At 1~s the spike \emph{difference} changed sign. Both mean scores remained positive and the interval for the difference included zero. At 50~ms all seven preparations showed a positive spike difference and a negative voltage difference.

\section{Sensitivity to bin width and firing rate}\label{supp:sensitivity}

Using adjacent spike bins of width 20 or 100~ms gave differences of $+0.0225$ and $+0.0056$ bits, respectively. Changing the width also changes the lag between adjacent bins. At 50~ms we circularly shifted one cell's present--future pairs relative to the other's, preserving each cell's transition counts. Subtracting the median score from 99 shifts reduced the difference to $+0.0358$ bits.

In 72 matches both cells had at least ten occupied bins in both regimes. For each cell we randomly thinned the more active regime to equalise occupancy. Across 250 draws the difference fell from $+0.1138$ to $+0.0387$ bits. Thinning also alters timing. These checks show that the size of the contrast depends on how activity is sampled.

%\clearpage
\section{Why can the voltage score be negative?}\label{supp:recordings}

Equation~\eqref{eq:posterior} gives $W_{\rm obs}\geq-I(A:B)$. Dependence between present inputs is necessary for a negative score, but does not guarantee one. A negative value can arise when the two local terms count the same predictive information twice~\cite{Barrett2011,Mediano2019Comparison}.

\begin{figure}[htbp]
 \centering
 \includegraphics[width=0.93\linewidth]{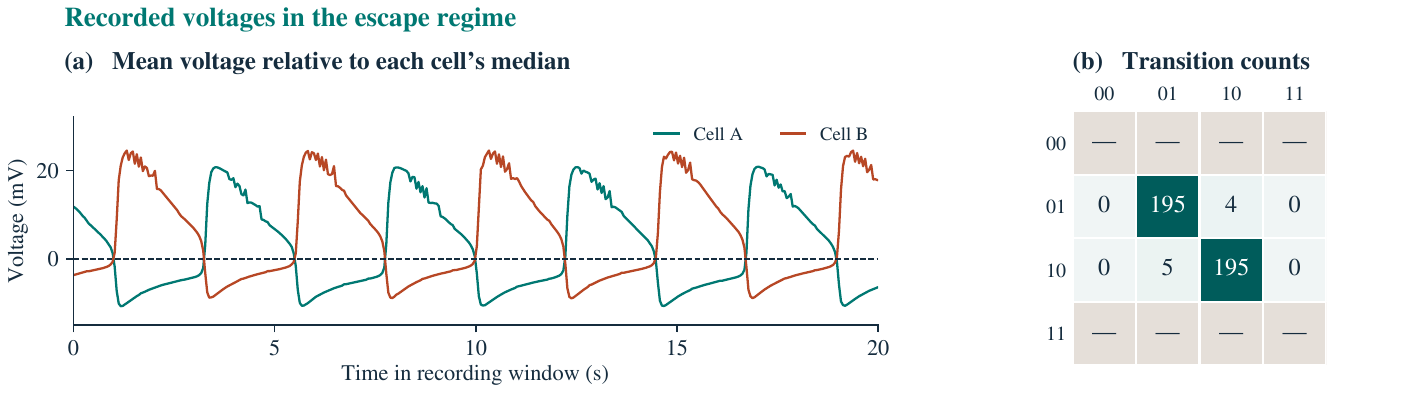}
 \caption{Redundancy in a 20~s escape recording~\cite{Morozova2022,GMdata}. (a) Mean voltages in 50~ms bins relative to each cell's median. (b) Counts for the 399 transitions, with present words in rows and future words in columns. Dashes mark unobserved inputs.}
 \label{fig:neural-bases}
\end{figure}

In escape recording \texttt{951\_060} ($g_{\rm syn}=600$~nS, $g_{\rm H}=450$~nS, threshold $-50$~mV), the two median voltages were $-47.82$ and $-50.03$~mV. Only $01$ and $10$ occurred (Fig.~\ref{fig:neural-bases}). Of 199 transitions from $01$, four switched to $10$. Of 200 transitions from $10$, five switched to $01$. Either cell specified the pair at both times, so the joint and both local mutual informations were identical. Thus
\[
 W_{\rm obs}=0.8446-0.8446-0.8446=-0.8446\ \text{bits}.
\]
The responses to $00$ and $11$ remain unknown. The score describes predictability in the recording and cannot establish the value of $W$ under independent preparation.

\section{A four-state test for a single biological pathway}\label{supp:interface}

Suppose a receptor at $A$ can accept a polarisation qubit and we can retrieve it at $B$ after a fixed delay. Retrieval at $A$ instead would test storage. The coherent mapping and retrieval are experimental requirements that the voltage recordings cannot establish.

Send half of $\ket{\Phi^+}=(\ket{HH}+\ket{VV})/\sqrt{2}$ through the path. On fresh trials compare the retained reference with the retrieved qubit in either the horizontal/vertical ($Z$) or diagonal/antidiagonal ($X$) basis. Fix any basis correction independently of the test data. The commuting observables $Z\otimes Z$ and $X\otimes X$ have $\ket{\Phi^+}$ as their unique common $+1$ eigenstate. The probability of failing either test is at most the sum of the mismatch probabilities, so
\begin{equation}
 F_{\Phi^+}=\langle\Phi^+\vert\rho_{RB}\vert\Phi^+\rangle\geq1-e_Z-e_X .\label{eq:path-fidelity}
\end{equation}
A product state has squared overlap at most $1/2$ with $\ket{\Phi^+}$, and the same holds for any separable mixture~\cite{Guehne2009}. A measure-and-prepare channel always produces such a mixture with the reference~\cite{Horodecki2003}.

Equivalently, prepare $\ket{H},\ket{V},\ket{+},\ket{-}$ with equal probabilities as in Sec.~\ref{supp:quantum-record}. Keep the basis and label hidden from the channel. The mean probability of recovering the correct label in its preparation basis is
\[
 P_{\rm correct}=1-\tfrac12(e_Z+e_X).
\]
A lower confidence limit above $3/4$ therefore certifies $F_{\Phi^+}>1/2$ for the equivalent reference experiment. This assumes calibrated qubit measurements and a trace-preserving channel. Define trials in advance and include losses explicitly. If success is heralded independently of the measurement choices, a conditional test concerns only that branch.

Heralded excitation~\cite{Alvarez2025}, molecular two-photon absorption~\cite{Landes2024} and microwave--optical conversion~\cite{Mirhosseini2020} each address part of the experimental challenge. None alone demonstrates transfer through the biological path. Block direct optical and electrical bypasses and repeat the test with the path interrupted. For electrode readout, select the analysis basis before irreversible amplification. To test integration across two sites, prepare both inputs independently in the same update and apply Eq.~\eqref{eq:preservation} to both directions of exchange. Success on one path alone cannot establish $W>2$.
\end{document}